\documentclass[final,preprint,showpacs]{elsarticle}
\usepackage{graphicx}% Include figure files
\usepackage{epsf}
\usepackage{epsfig}
\usepackage{amssymb}
\usepackage{xcolor}
\usepackage{graphicx}
\usepackage{array}
\usepackage{ragged2e}
\usepackage{amsmath}
\usepackage{mathptmx}
\usepackage{epstopdf}

\begin{document}
	
\begin{frontmatter}
%\preprint{AIP/123-QED}
\pagenumbering{arabic}

\title{Impact of Mn doping on the structural, transport, and electronic properties of CoSn Kagome semimetal} 

\author{Rajesh Kumar Sahu$^{1,2}$, Sanskar Mishra$^{3}$, Palash Kumar Dey$^{1,2}$, Amrendra Kumar$^{2,4}$, Pabitra Sahu$^1$, M. N. Singh$^1$, Archna Sagdeo$^{1,2}$, Rashmi Singh$^5$, Prashant Shahi$^3$, C. Kamal$^{2,4}$, Soma Banik$^{1,2*}$}
\address{$^1$Indus Synchrotrons Utilization Division, Raja Ramanna Centre for Advanced Technology, Indore, 452013, India.}
\address{$^2$Homi Bhabha National Institute, Training School Complex, Anushakti Nagar, Mumbai, 400094, India.}
\address{$^3$Deen Dayal Upadhyaya Gorakhpur University, Gorakhpur 273009, India}
\address{$^4$Theoretical and Computational Physics Laboratory, Semiconductor Lasers and Devices Division, Raja Ramanna Centre for Advanced Technology, Indore 452013, India}
\address{$^5$Photonics Materials Technology Section, Raja Ramanna Centre for Advanced Technology, Indore 452013, India}
 
\date{\today}

\begin{abstract} 

The unique electronic structure of hole-doped CoSn Kagome semimetals has attracted considerable interest owing to their novel transport properties. Here, we have investigated the structural, transport, and electronic properties of Co$_{1-x}$Mn$_x$Sn single crystals ($x$~=~0.01, 0.05, and 0.08), where Mn atoms acts as hole doping at the Co atomic site. Increasing $x$ expands the Kagome lattice without inducing any temperature-dependent structural phase transition. The temperature-dependent resistivity and Seebeck coefficient exhibit anomalous behavior for $x$~=~0.05, yielding a large thermoelectric power factor of 7 mWm$^{-1}$K$^{-2}$ at 300~K. Core-level broadening with increasing $x$ indicates enhanced hybridization among the valence electronic states. The topological flat band persists at approximately -0.14 eV below $E_F$ for all compositions. The density of Mn 3$d$ states found to increase and shifts towards $E_F$ with the increasing $x$. The Coulomb correlation energy of Co 3$d$ states also increases with increasing $x$. Resonant photoemission spectroscopy reveals valence fluctuations involving divalent and trivalent Co and Mn 3$d$ states, consistent with Co and Mn L$_{2,3}$-edge X-ray absorption spectroscopy. The dependence of $x$ on the thermoelectric power factor is found to be associated with the density of divalent and trivalent Co and Mn 3$d$ states near $E_F$. The tunability of the thermoelectric power factor with temperature and composition establishes Co$_{1-x}$Mn$_x$Sn as a promising material for thermoelectric applications.

\end{abstract}

\begin{keyword}
	A. Kagome materials ; B. Thermoelectricity ; C. Photoelectron spectroscopy; D. Partial density of states; E. Resonant photoemission 
\end{keyword}
\end{frontmatter}
%\maketitle

\section{Introduction}
CoSn is a Pauli paramagnetic Kagome semimetal characterized by a unique electronic structure featuring topological flat bands near the $E_F$ and Dirac points \cite{Vijay24, Vijay23, Meier20, Kang20}. The flat bands arise from completely destructive interference of electron wavefunctions within the lattice, trapping electrons and quenching the kinetic energy \cite{Kang20,Li18}. The Dirac points form at the corners of the Brillouin zone due to the hexagonal sublattice symmetry, similar to graphene \cite{Kang20,Li18}. There has been immense interest in the CoSn Kagome semimetal to engineer the topological flat bands and Dirac points for the potential applications in next-generation quantum computing, spintronics, and low-energy electronics. Tuning of the electronic flat bands in Kagome materials can be achieved with chemical doping \cite{Vijay24,Vijay23,Sales21}, pressure \cite{Xu25}, magnetic fields \cite{Multer23}, and electric fields \cite{Xie25}. Chemical doping with Fe, Ni, or In atoms in the CoSn Kagome semimetal causes a shift in the $E_F$ relative to the flat bands and Dirac points that modifies the transport and the magnetic properties \cite{Vijay24,Vijay23,Sales21}. A crossover from positive to negative magnetoresistance reported in Co$_{1-x}$Fe$_x$Sn due to the spin-glass behavior in the composition range from 0.02$<x<$0.4 attributed to quasi-localized flat band states near the $E_F$ \cite{Vijay23}. Type-A antiferromagnetic ordering with local symmetry breaking has been observed at higher Fe doping concentrations $x>$0.55 in Co$_{1-x}$Fe$_x$Sn with a flat band state shift towards $E_F$ \cite{Yang24,Xie21}. Doping Ni atoms at the site of Co atoms in Co$_{1-x}$Ni$_x$Sn further suppresses the weak paramagnetic response of CoSn and moves flat bands away from the $E_F$ \cite{Sales21}. When the Sn atomic site is doped with an In atom in CoSn$_{1-x}$In$_x$, a long-range AFM order has been observed with a Neel temperature ($T_N$) of 32~K, and $E_F$ is found to move into the flat bands \cite{Sales22}.

Bringing the flat bands close to the $E_F$ in Kagome materials enables exotic strongly correlated quantum phases due to high density of states (DOS) and low kinetic energy. When these flat bands exist at and near the $E_F$, the high DOS allows electron-electron interactions to dominate over kinetic energy, promoting pairing that can lead to unconventional superconductivity. It is reported that the Van Hove singularity in the Kagome lattice of CsV$_3$Sb$_{5-x}$Sn$_x$ drives the coexistence of charge density wave order and unconventional superconductivity \cite {Oey22}. The high DOS can also lead to a significant energy split between spin-up and spin-down bands, thereby reducing the total energy of the system, which gives rise to the ferromagnetic instabilities. Stoner-type ferromagnetism has been observed in Kagome metals like Fe$_3$Sn \cite{Sales14} and Fe$_3$Sn$_2$ \cite{Lin18} and negative magnetoresistance in Sc$_3$Mn$_3$Al$_7$Si$_5$\cite{Samanta24}. Spin-orbit coupling and strong electron correlations associated with these topological flat bands are found to suppress lattice thermal conductivity, which boosts the thermoelectric efficiency in these materials. Kagome metal Ni$_3$In$_{1-x}$Sn$_x$ is shown to have high power factors up to 5 mW/mK$^2$ at 300~K \cite{Gramroudi25}. Moreover, Kagome materials like CoSn, Mn$_3$Sn, and YCr$_6$Ge$_6$ are proposed to serve as promising quantum computing platforms due to strong electron correlations, topological phases, and robust 3D/quasi-2D flat band features near the $E_F$.

In the present work, we have investigated the effect of small doping concentrations of Mn atoms at the site of Co atoms in Co$_{1-x}$Mn$_x$Sn with the motivation that Mn atoms will introduce local moments and modify the DOS near the $E_F$, thereby tuning the physical properties. We have reported the detailed study of crystal structure, transport properties, and electronic structure of Co$_{1-x}$Mn$_x$Sn as a function of composition ($x$) and temperature. The crystal structure of the doped compositions is found to expand with the increase in $x$ with no signature of temperature-dependent phase change. An increase in the resistivity and the $S$ at 100~K with the increasing $x$ is associated with the increased localization effect of the flat band states. Anomalous behavior in the temperature dependence of $S$ and the thermoelectric power factor is obtained for $x$ = 0.05 as compared to $x$ = 0.01 and 0.08. The nature of the partial density of Co $3d$ and Mn $3d$ flat band states near $E_F$ has been determined from both resonant photoemission (RPES) and DFT calculations to explain the behavior of $S$ and the thermoelectric power factor in Co$_{1-x}$Mn$_x$Sn.

\section{Experimental Methods and Computational Details}
Single crystals of Co$_{1-x}$Mn$_x$Sn ($x$ = 0.01, 0.05, 0.08) were grown using the self-flux method, with Sn as the flux. High-purity elements Co, Mn, and Sn from Alfa Aesar (with 99.999$\%$ purity) were mixed in atomic ratios of 7.92:0.08:92, 7.6:0.4:92, and 7.36:0.64:92 for the compositions with $x$ = 0.01, $x$ = 0.05, and $x$ = 0.08, respectively. The mixture of elements was sealed in evacuated quartz ampules under a vacuum of ~1.6~$\times$~10$^{-6}$ mbar. The sealed quartz ampule was heated to 1130~$^{\circ}$C at a rate of 120~$^{\circ}$C/h and held at this temperature for 24 hours to ensure complete dissolution \cite{Vijay24, Meier20}. The temperature was then reduced to 900~$^{\circ}$C at a cooling rate of 6~$^{\circ}$C/h and held for 1 hour, followed by further cooling to 618~$^{\circ}$C at a slow rate of 1~$^{\circ}$C/h \cite{Vijay24, Meier20}. The ampule was then removed and centrifuged to separate the liquid Sn flux from the Co$_{1-x}$Mn$_x$Sn single crystals. Powder X-ray diffraction (XRD) at h$\nu$ = 17~keV was performed at 300~K as well as a function of temperature in the range from 100~K to 300~K in the cooling cycle at the ADXRD beamline, BL-12, Indus-2 synchrotron for all $x$. Powder samples filled in the 0.3~mm diameter capillary tubes were cooled using a liquid nitrogen jet. Before recording the XRD data, the sample temperature was stabilized for 5~min. XRD patterns were recorded on powder samples using an Image Plate Mar-345 detector. The sample to detector distance and photon energy were calibrated using the LaB$_6$ NIST standard. The XRD patterns are generated from the diffraction rings obtained by Image plate data using Fit2D software. The chemical compositions were determined by a commercial field emission scanning electron microscope (Carl Zeiss, Sigma02) equipped with an energy-dispersive spectrometer (EDS) silicon drift detector (make: EDAX). The bulk compositions obtained from EDS are Co$_{0.99}$Mn$_{0.01}$Sn for $x$ = 0.01, Co$_{0.88}$Mn$_{0.05}$Sn$_{1.07}$ for $x$ = 0.05, and Co$_{0.89}$Mn$_{0.08}$Sn$_{1.03}$ for $x$ = 0.08. The samples with $x$ = 0.05 and $x$ = 0.08 are found to be slightly off-stoichiometric, with Sn enriched and Co deficient due to the Sn flux present in the sample. Scanning electron microscopy (SEM) has been performed on all the compositions to determine the dimension and shape of the crystallites. Transmission electron microscopy (TEM) measurements on the single crystal fragments were performed using Thermo Fisher Scientific Talos F200X G2 (S)TEM in the selected area electron diffraction (SAED) mode with $\leq$ 0.25~nm point resolution. The single crystal fragments were ultrasonicated and drop casted on the formvar/carbon coated TEM Cu grid, and the electron energy was kept at 200~ keV. The resistivity versus temperature was measured using a conventional 4-probe method keeping the direction of current along the c-axis of the crystal. The temperature dependence of the $S$ was measured using a homemade setup \cite{Shahi18}. For the $S(T)$ measurement, the temperature gradient was maintained along the c-axis with the help of a thin-film heater (resistance $\sim$120~$\Omega$) with a ratio $\frac{\Delta T}{T}$~$\sim$~1$\%$. An AuFe/Chromel differential thermocouple was used to measure temperature difference ($\Delta$T) with a precision of $\sim$~0.2$\%$. The maximum error in the measurement of $S(T)$ is $\sim$~0.5~$\mu V/K$. The samples used for electrical resistivity and Seebeck coefficient measurements were prepared separately. For these measurements, individual single crystals free from Sn-flux were selected, and any remaining surface-attached flux was carefully removed by polishing with a fine-grit silicon carbide sandpaper before the measurements. Photoemission measurements were carried out at the ARPES beamline, BL-10, Indus-2 synchrotron, using the SPECS Phoibos 150 electron energy analyzer. Atomically clean surfaces of the single crystals were obtained by argon ion sputtering at 1.5~keV for 30 minutes. Synchrotron XPS measurements were performed using h$\nu$ = 1066~eV with 0.5~eV energy resolution. The absence of the O $1s$ peak in all the samples confirms that there is no native oxygen present on the surface. The binding energy scale for all XPS measurements was calibrated using the standard procedure, with reference to the Ag $3d$ core-level lines and Ag Fermi edge. Additionally, the Fermi edge ($E_F$ = 0 eV) was used as a common energy reference for the spectroscopic measurements to ensure consistent energy calibration. As these samples are metallic in nature, so no charging effect was observed during the measurements. Resonant photoemission (RPES) measurements were performed by recording the valence band spectra with varying photon energies from 772~eV to 785~eV across the Co $2p_{3/2}$$-$$3d$ resonance and from 634~eV to 645~eV across the Mn $2p_{3/2}$$-3d$ resonance with the typical energy resolution between 0.4 to 0.3~eV. Co $3p-3d$ and Mn $3p-3d$ RPES data were recorded in the photon energy range from 35~eV to 78~eV with the energy resolution of 100~meV at 300~K.  Valence band (VB) data were recorded using a He-1 source from SPECS UVS 300 with h$\nu$= 21.2~eV and 100~meV energy resolution at 300~K. The base vacuum during all the photoemission measurements was 7~$\times$~10$^{-11}$ mbar in the experimental station at BL-10. X-ray absorption spectroscopy (XAS) measurements were performed at the XMCD, BL-20, at the Indus-2 synchrotron in total electron yield (TEY) mode.

Spin-polarized electronic structure calculations based on density functional theory \cite{Hohenberg64, Kohn65} have been carried out using the Vienna Ab initio Simulation Package (VASP) \cite{Kresse96}. We employed the projector-augmented-wave (PAW) pseudo-potentials \cite{kresse99} for describing electron-core interactions as implemented in VASP.  The generalized gradient approximation (GGA), parameterized by Perdew-Burke-Ernzerhof (PBE) \cite{Perdew96}, has been chosen for the exchange and correlation functional. The following valence electron configurations are used in the pseudo-potentials: Co : $4s^2$ $3d^7$, Mn: $4s^2$ $3d^5$, Sn: $5s^2$ $5p^2$. For the expansion of Kohn-Sham orbitals, a plane wave basis set is chosen with the kinetic energy cutoff of 400~eV. We performed full structural optimization (atomic positions and lattice parameters) using the conjugate gradient method, with convergence criteria of 10-6 eV for the total energy in the electronic self-consistent field (SCF) cycles and 0.02 eV/$\AA$ for the maximum component of the Hellmann-Feynman forces on each atom. The spin-orbit coupling (SOC) has been included in the calculations. For the simulation of Mn doping, we built a supercell 1$\times$1$\times$10 containing 30 Co and 30 Sn atoms and substituted one Co atom ($x$~=~0.03), two Co atoms ($x$~=~0.06), and three Co atoms ($x$~=~0.09) in the supercell by Mn atoms. The experimentally investigated concentrations (x = 0.01, 0.05, and 0.08) cannot be represented exactly using this 1$\times$1$\times$10 supercell because the number of substitutional Mn atoms must be an integer. Modelling the experimental concentrations would require substantially larger supercells, which would considerably increase the computational cost. Therefore, we selected this 1$\times$1$\times$10 supercell as computationally feasible to investigate the systemic evolution of the electronic structure with increasing Mn doping. We considered different possible geometric (near and far) and magnetic (FM and AFM) configurations for the dopant Mn atoms. For the Brillouin zone (BZ) integration, we used Monkhorst-Pack k-mesh of sizes 15$\times$15$\times$11 for the unit cell and 15$\times$15$\times$1 for the supercell in the structural optimization calculations. For DOS calculations, we employed the tetrahedron method with Bl$\ddot{o}$chl corrections \cite{Blochl94} along with an increased k-mesh size of 21$\times$21$\times$1.

\section{Results and Discussions}

\begin{figure}[h]
	\epsfxsize=120mm
	\epsffile{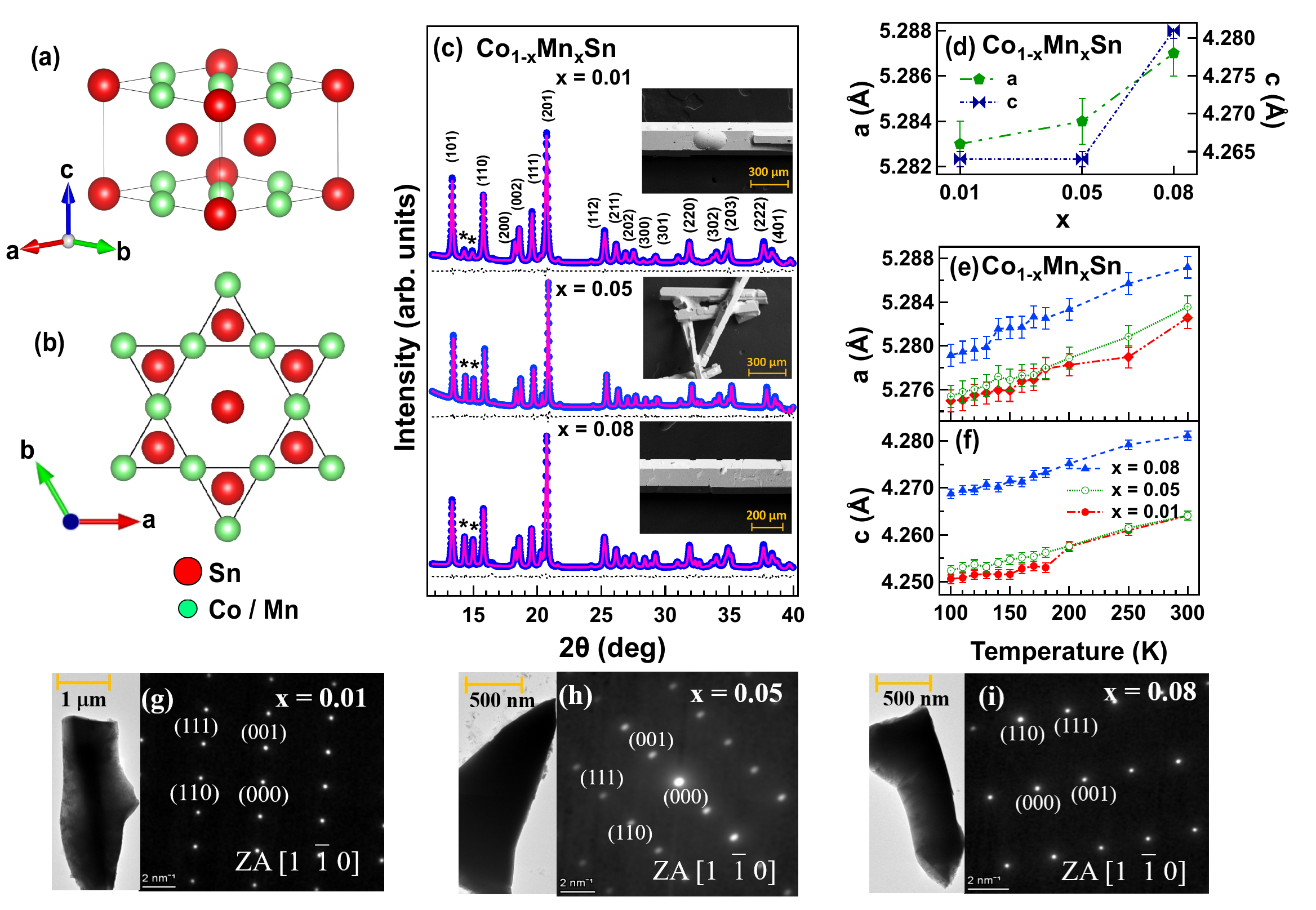}
	\vskip -0.2cm
	\caption { Crystal structure of Co$_{1-x}$Mn$_x$Sn showing (a) the Kagome planes along the c-axis and (b) the top view of the Kagome net with the corner-sharing triangles and Sn hexagon. (c) XRD pattern of Co$_{1-x}$Mn$_x$Sn with $x$ = 0.01, 0.05, and 0.08 shown with blue markers. The solid pink line is the Lebail fitting, and the dashed black line is the residue. Inset in (c) shows the SEM image of the single crystals. (d) shows the variation of lattice parameters $a$ (left scale) and $c$ (right scale) as a function of composition ($x$). Temperature-dependent variation of lattice parameters $a$ and $c$ for $x$~=~0.01, 0.05 and 0.08 are shown in (e) and (f), respectively. (g)-(i) SAED patterns obtained from TEM measurements for $x$~=~0.01, 0.05 and 0.08, respectively indexed along the [1$\bar{1}$ 0] zone axis.}
	\label{fig1}
	\vskip -0.2cm
\end{figure}

Co$_{1-x}$Mn$_x$Sn has a hexagonal B35 crystal structure with the $P6/mmm$ space group \cite{Meier20,Kang20,Sales21} where Co and Mn atoms are at the Wyckoff site $3f$ in the Kagome $ab$ plane, and Sn atoms are at two distinct Wyckoff sites, $1a$ and $2d$, as shown in Fig. 1(a). The Kagome network with the specific arrangement of Co/Mn and Sn atoms is shown in Fig. 1(b). The single crystals of Co$_{1-x}$Mn$_x$Sn found to grow thin rod-like for all the compositions, as shown in the inset of Fig. 1(c). Powder XRD patterns of Co$_{1-x}$Mn$_x$Sn single crystals were obtained by grinding the crystals to a fine powder in a mortar and pestle. The XRD pattern of all $x$ in Fig. 1(c) confirms a single hexagonal phase. Peaks marked with $\text{*}$ in Fig. 1(c) are due to the contribution of flux in the $\beta$$-$Sn phase. The excess Sn flux is probably not going inside the single crystals otherwise it could have lead to the impurity/secondary phases which could have been clearly seen in the XRD pattern. The lattice parameters of all $x$ were determined from Le Bail refinement using Jana 2006 software \cite{Petricek06}. We find that both $a$ and $c$ increase with the increase in $x$ as shown in Fig. 1(d). Both the phenomena of expansion of the Kagome lattice and the crystallite growing into rod-like shapes with the increase in Mn doping in CoSn are associated with the intrinsic lattice strain developed in this system as the Mn atom has a larger atomic radius than the Co atom. The Sn phase fraction obtained from the Le Bail refinement is 14$\%$, 19$\%$ and 26$\%$ for $x$~=~0.01, 0.05, and 0.08, as compared to the B35 hexagonal phase. To explore any structural phase transition in this system, we have performed temperature-dependent XRD on $x$~=~0.01, 0.05 and 0.08 compositions in the temperature range from 100~K to 300~K. All the XRD patterns are shown in the supplementary information, Fig. S1. The lattice parameters estimated from Le Bail refinement are shown in Figs. 1(e) and 1(f). Both the lattice parameters $a$ and $c$ for the $x$~=~0.01, 0.05 and 0.08 compositions were found to increase with rising temperature due to the phenomenon of thermal expansion. We have not observed any structural phase transformation within the investigated temperature range. Transmission electron microscopy (TEM) and selected-area electron diffraction (SAED) measurements were performed on Co$_{1-x}$Mn$_x$Sn ($x$ = 0.01, 0.05, and 0.08) for investigating the single crystallinity of these samples. The TEM images revealed elongated, irregularly shaped crystal fragments as shown in the left panel of Fig.1 (g), (h), and (i). The corresponding SAED patterns in the right panel of Fig. 1 (g), (h), and (i) showed distinct diffraction spots, indicating crystalline order in these crystals. The diffraction patterns were indexed along the [1$\bar{1}$ 0] zone axis, with representative reflections assigned to the (111), (001), and (110) planes. The sharp spots observed in the TEM data confirmed that the grown crystals are single crystalline in nature and there is no contribution of secondary phases due to the excess Sn flux.

\begin{figure}[h]
	\epsfxsize=120mm
	\epsffile{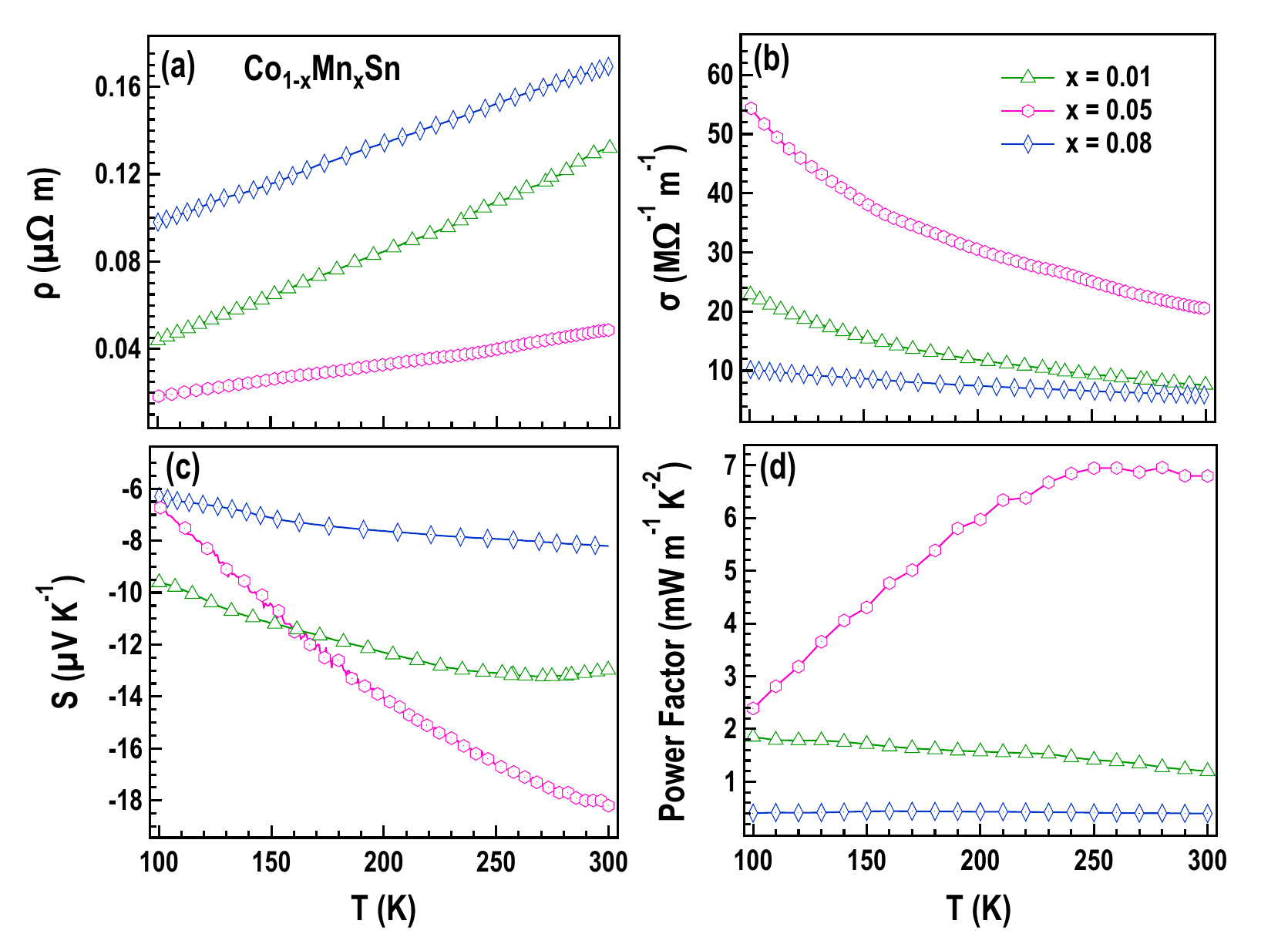}
	\vskip -0.2cm
	\caption {Transport properties of Co$_{1-x}$Mn$_x$Sn with $x$ = 0.01, 0.05, and 0.08 showing  dependence of temperature on (a)$\rho$, (b) $\sigma$, (c) Seebeck coefficient ($S$), and (d) thermoelectric power factor.}
	\label{fig2}
	\vskip -0.2cm
\end{figure}

In Figs. 2(a), (b), (c), and (d), we have shown the absolute resistivity ($\rho$), conductivity ($\sigma$), $S$, and thermoelectric power factor ($S^2$$\sigma$), respectively, for all $x$ in the temperature range from 100~K to 300~K. In Fig. 2(a), the $\rho$ of $x$~=~0.05 is found to decrease as compared to $x$~=~0.01, which is not a normal behavior. In general, $\rho$ increases with doping in metals and has been associated with the fundamental mechanisms like impurity scattering, lattice strain, and charge differences. A similar kind of decrease in $\rho$ has been reported in Ag single crystal with Cu doping \cite{Kim14} that is associated with the change in electronic structure and suppression of the vacancy formation. Further, it is observed that $\rho$ increases for $x$~=~0.08 as compared to $x$~=~0.01 and 0.05. Here, the anomalous change in the value of $\rho$ with increasing $x$ is associated mainly with the lattice strain, which causes the increase in near-neighbor interactions and influences the changes in electronic structure. In Fig. 2(b), the value of $\sigma$ is found to be largest for $x$~=~0.05, which indicates that there is a large density of conduction electrons in this system. The prominent change in the curvature of $\sigma$ with temperature for different $x$ in Fig. 2(b) is associated with the changes in electronic structure and discussed in detail later.  

The value of $S$ at 100 K in Fig. 2(c) for $x$ = 0.01, 0.05, and 0.08 single crystals is found to be -9.6 $\mu$V/K, -6.73 $\mu$V/K, and -6.29 $\mu$V/K, respectively. The systematic change in the value of $S$ from more negative to less negative with an increase in $x$ indicates an increase in the hole-like carrier in this system. At 300~K, the value of $S$ is -12.9 $\mu$V/K for $x$~=~0.01, -18.3 $\mu$V/K for $x$ = 0.05, and -8.2 $\mu$V/K for $x$ = 0.08. An anomalous behavior is observed for $x$~= 0.05 at 300~K, where the value of $S$ is more negative than for $x$~=~0.01. Moreover, the curvature of $S$ as a function of temperature for $x$~=~0.05 is also different than for $x$~=~0.01 and $x$~=~0.08. The composition $x$~=~0.05 showed enriched Sn and Co deficiency, which could lead to this anomalous behavior of $S$, mainly associated with the valence states of Co, Mn, and Sn. The negative value of $S$ for all $x$ is associated with the d-d hybridization. The d-d hybridization can be understood like this: Co has three unpaired electrons in the valence shell, which can hop to the near-neighbor site via d–d hybridization and have spin pairing that gives rise to the localized flat band near $E_F$ in CoSn. On the other hand, Mn has five unpaired electrons in the valence shell, which participates in the hopping between Mn and Co states. Thus, while pairing three Co $3d$ spins with the three Mn $3d$ spins gives rise to the localized renormalized flat band in the alloys with $x$~$>$~0, the unpaired two extra electron contributes to less localized states near $E_F$. Since the extra electrons participate in the conduction with the Mn doping, the negative value of the Seebeck coefficient is hence observed. 

The thermoelectric power factor $S^2$$\sigma$ has been estimated for all $x$ and plotted as a function of temperature in Fig. 2 (d). The variation of the thermoelectric power factor in the temperature range from 100 ~K to 300 ~K for $x$~=~0.01 is between $\approx$~1.8 and 1.2 ~mW$m^{-1}K^{-2}$; for $x$~=~0.05, it is between $\approx$~2.2 and 7 mW$m^{-1}K^{-2}$; and for $x$~=~0.08, it is found to be almost constant, $\approx$~0.4 mW$m^{-1}K^{-2}$. The observed increasing trend in the power factor for $x$~=~0.05 depends mainly on the behavior of $\sigma$ (Fig. 2(b)) and, hence, depends on the DOS at $E_F$. The power factor reported in other Co-based Kagome lattice materials like Co$_3$Sn$_{1.6}$In$_{0.4}$S$_2$ and Co$_{2.6}$Fe$_{0.4}$Sn$_2$S$_2$ is about 1.32~mW$m^{-1}K^{-2}$ and 1~mW$m^{-1}K^{-2}$ respectively at around 300-310~K \cite{Corps15, Mangelis17}, while the power factor of Ni$_{2.9}$Co$_{0.1}$Sn is $\sim$ 5~ mW$m^{-1}K^{-2}$ at 350~K \cite{Mehnert26}. The value of $S$($\sigma$) at 300~K for  $x$~=~0.05 is $\sim$-18 $\mu$V/K (205350~$\Omega^{-1}cm^{-1}$) , for Co$3$Sn$_{1.6}$In$_{0.4}$S$_2$ is $\sim$-79 $\mu$V/K (2115~$\Omega^{-1}cm^{-1}$) \cite{Corps15} and for Co$_{2.6}$Fe$_{0.4}$Sn$_2$S$_2$ is $\sim$-70 $\mu$V/K (2046~$\Omega^{-1}cm^{-1}$).  We find that the small value of $S$ and extremely large value of  $\sigma$ obtained in $x$~=~0.05 as compared to the other Co-based Kagome lattice materials indicate that there is nearly flat energy dependence on the DOS around the $E_F$.

\begin{figure}[h]
	\epsfxsize=110mm
	\epsffile{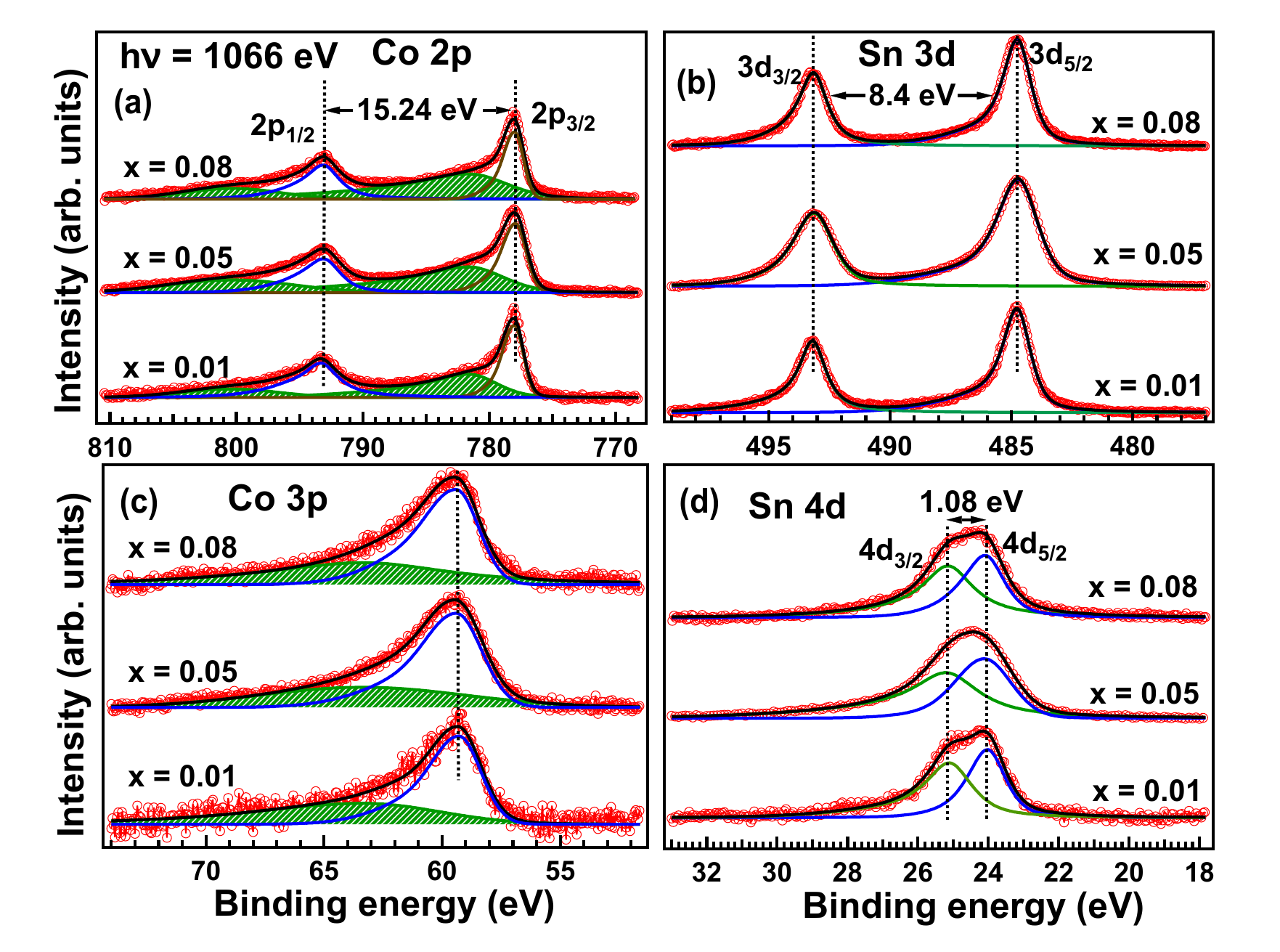}
	\vskip -0.2cm
	\caption {XPS core levels of Co$_{1-x}$Mn$_x$Sn ($x$ = 0.01, 0.05, and 0.08) measured at h$\nu$ = 1066 eV: (a) Co $2p$, (b) Sn $3d$, (c) Co $3p$, (d) Sn $4d$. Solid lines are the fitting (details described in the text). Dashed lines show the position of peaks. Shaded regions in (a) and (c) show the correlation satellite features in Co $2p$ and Co $3p$ core levels.}
	\label{fig3}
	\vskip -0.2cm
\end{figure}

XPS core level spectra of Co $2p$, Sn $3d$, Co $3p$, and Sn $4d$ for all $x$ are shown in Fig. 3(a) to (d), respectively. The inelastic background has been subtracted from every spectrum using the Tougaard method \cite{Tougaard89}. The spectra were fitted using a least-squares error minimization procedure and Doniach–Sunjic (DS) line shape \cite{Doniach70}. All the instrumental parameters were kept constant throughout the fitting process. In Fig. 3(a), the peak position of the Co $2p_{3/2}$ core level is marked by a dotted line at 778~eV for all compositions ($x$), which is consistent with previously reported values for CoSn\cite{Vijay24}. However, the spin–orbit splitting (SOS) is reduced from 15.5~eV in parent CoSn\cite{Vijay24} to 15.24~eV for all Mn-doped compositions ($x$). Such a change in SOS is associated with a change in hybridization and near neighbor (nn) interactions \cite{Vijay24,Vijay23,Banik21}. In CoSn, the Co atoms in the Kagome network (see Fig. 1(b)) interact with other Co atoms with $3d^7$ valence electrons, while when a Mn atom is doped at the site of Co atoms in the Kagome network, then there is interaction between the $3d^7$ valence electrons of Co and the $3d^5$ valence electrons of Mn. Thus, the reduction in SOS can therefore be attributed to the interaction of Co $3d$ valence electrons with the smaller number of neighboring Mn $3d$ valence electrons \cite{Banik21}. The green shaded regions in Figs. 3(a) and (d) denote the satellite peaks in Co $2p$ and Co $3d$ core levels associated with the presence of strong $3d$–$3d$ electron correlation in this system. In Fig. 3(b) the SOS in the Sn $3d$ core level is found to be 8.4~eV, which matches with the value reported for elemental Sn (8.4~eV) \cite{Moulder92}. The peak positions of Co $3p$ and Sn $4d_{5/2}$ are located at 59.4~eV and 24.1~eV, respectively, as shown in Figs. 3(c) and 3(d). These positions are shifted toward higher binding energy compared to the reported values for CoSn (58.5~eV for Co $3p$ and 23.5~eV for Sn $4d_{5/2}$) \cite{Vijay23}. Such shifts toward higher binding energy can be attributed to the enhanced hybridization between the valence states of Co and Mn \cite{Banik12}. Furthermore, the SOS in the Sn $4d$ peak (Fig. 3(d)) increases from 1.05 eV in CoSn \cite{Vijay23} to 1.08 eV in Mn-doped CoSn, which indicates enhanced hybridization between Mn and Sn valence states. Interestingly, we have observed that the full width at half maximum (FWHM) of all the core levels shown in Fig. 3(a) to (d) not only increases with $x$, but there is an anomalous increase in the FWHM of the core level peaks of $x$~=~0.05 as compared to $x$~=~0.01 and $x$~=~0.08.     

        \begin{figure}[h]
	\epsfxsize=120mm
	\epsffile{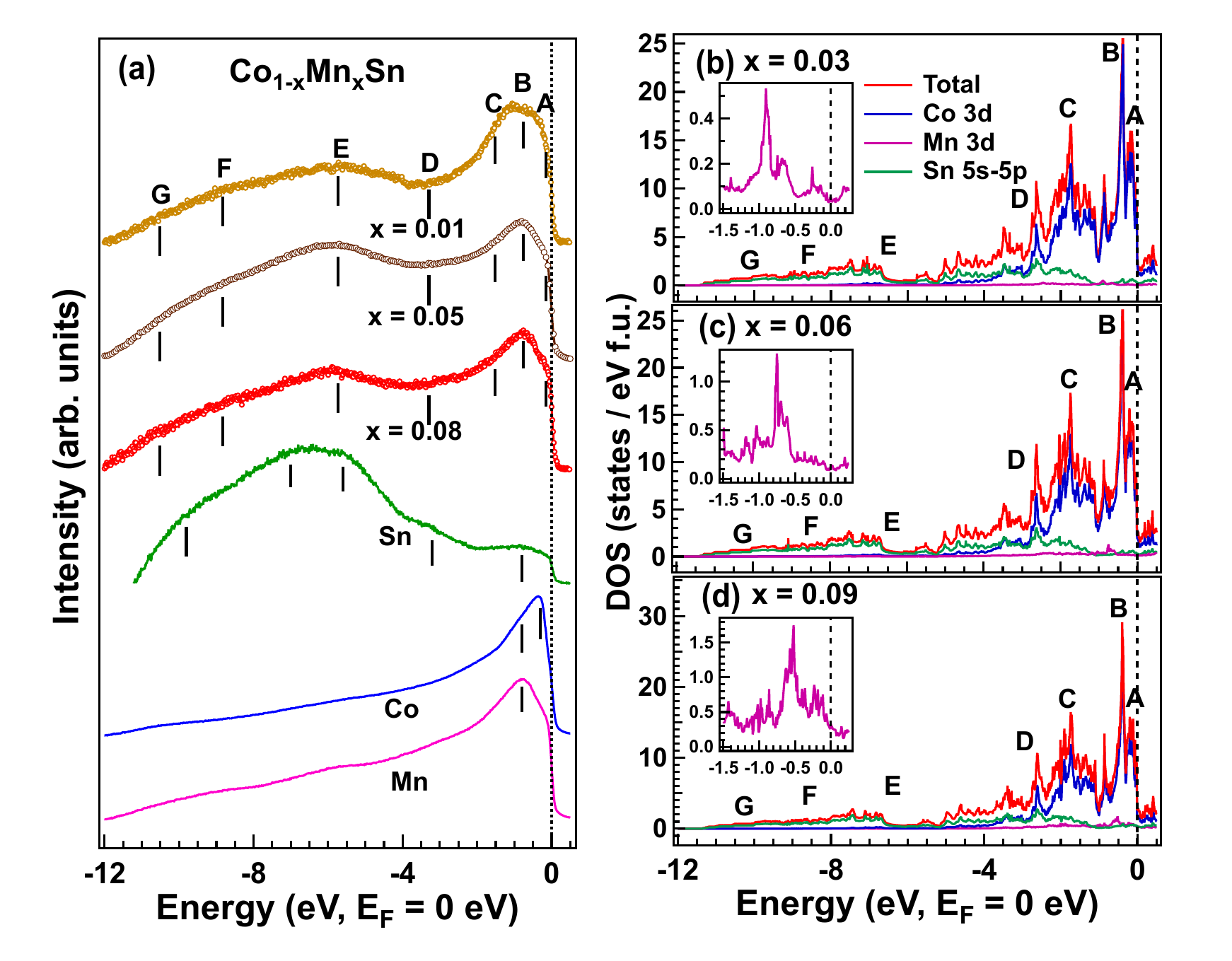}
	\vskip -0.2cm
	\caption {(a) VB spectra of Co$_{1-x}$Mn$_x$Sn with $x$ = 0.01, 0.05, and 0.08 compared with the elemental Mn, Co, and Sn metals. Ticks show the position of the VB features. The total and partial DOS for (b) $x$ = 0.03, (c) $x$ = 0.06 and (d) $x$ = 0.09 obtained from DFT calculations are shown (details described in the text). Inset in (b), (c) and (d) showed the zoomed PDOS of Mn $3d$ states.}
	\label{fig4}
	\vskip -0.2cm
\end{figure}

Fig. 4(a) shows the He-1 (h$\nu$ = 21.2~eV) valence band (VB) spectra of Co$_{1-x}$Mn$_x$Sn compared with the VB spectra of elemental Co, Mn, and Sn metals. 7 distinct features marked as A, B, C, D, E, F, and G were identified in the VB of Co$_{1-x}$Mn$_x$Sn from the VB features in the elemental Co, Mn, and Sn metals (in Fig. 4(a)) as well as from the DOS calculations (in Fig. 4(b), (c) and (d)). The VBs of all $x$ in Fig. 4(a) are found to be much broader as compared to the elemental VBs of Co, Mn, and Sn, which indicates finite hybridization between Co $3d$, Mn $3d$, and Sn $5s-5p$ valence states. It is quite evident in the DOS calculations as well as in the elemental VB spectra that the features A and B are the hybridized Co $3d$ and Mn $3d$ states, while features C, D, E, F, and G are associated with the hybridized Sn $5s-5p$ states. As the Sn $5s-5p$ partial DOS (PDOS) lie far below the $E_F$ (Fig. 4(b)-(d)) thus, the contribution of the small Sn flux will not affect the states at and near to the $E_F$ which are responsible for the transport properties. On comparing the total DOS and PDOSs as a function of $x$ in Fig. 4(b)-(d), we find that there are negligible changes in the PDOS of Co $3d$ and Sn $5s-5p$ states between $x$~=~0.03 and 0.06. For $x$~=~0.09, the intensity of the features B and D increases while the intensity of features A and C decreases (see Fig. 4(d)) as compared to $x$~=~0.03 and 0.06. The Mn $3d$ PDOS for $x$~=~0.03, 0.06, and 0.09 are shown in the inset of Figs. 4(b), (c), and (d), respectively. The peak of the Mn $3d$ PDOS lies far from $E_F$ as compared to the Co $3d$ PDOS. Moreover, with the increase in $x$, we find that the Mn $3d$ peak in the inset of Figs. 4 (b), (c), and (d) is found to shift towards $E_F$, and also there is an increase in Mn $3d$ PDOS at $E_F$. We have observed small differences in the energy position of the experimentally determined VB features as compared to the theoretical DOS calculations. The reason for this difference in the energy positions between experiment and theory is because the calculations were performed for the ideal sample, and the effects like minor composition variation, antisite disorders, and defects present in the system are not taken into account.

 \begin{figure}[h]
	\epsfxsize=120mm
	\epsffile{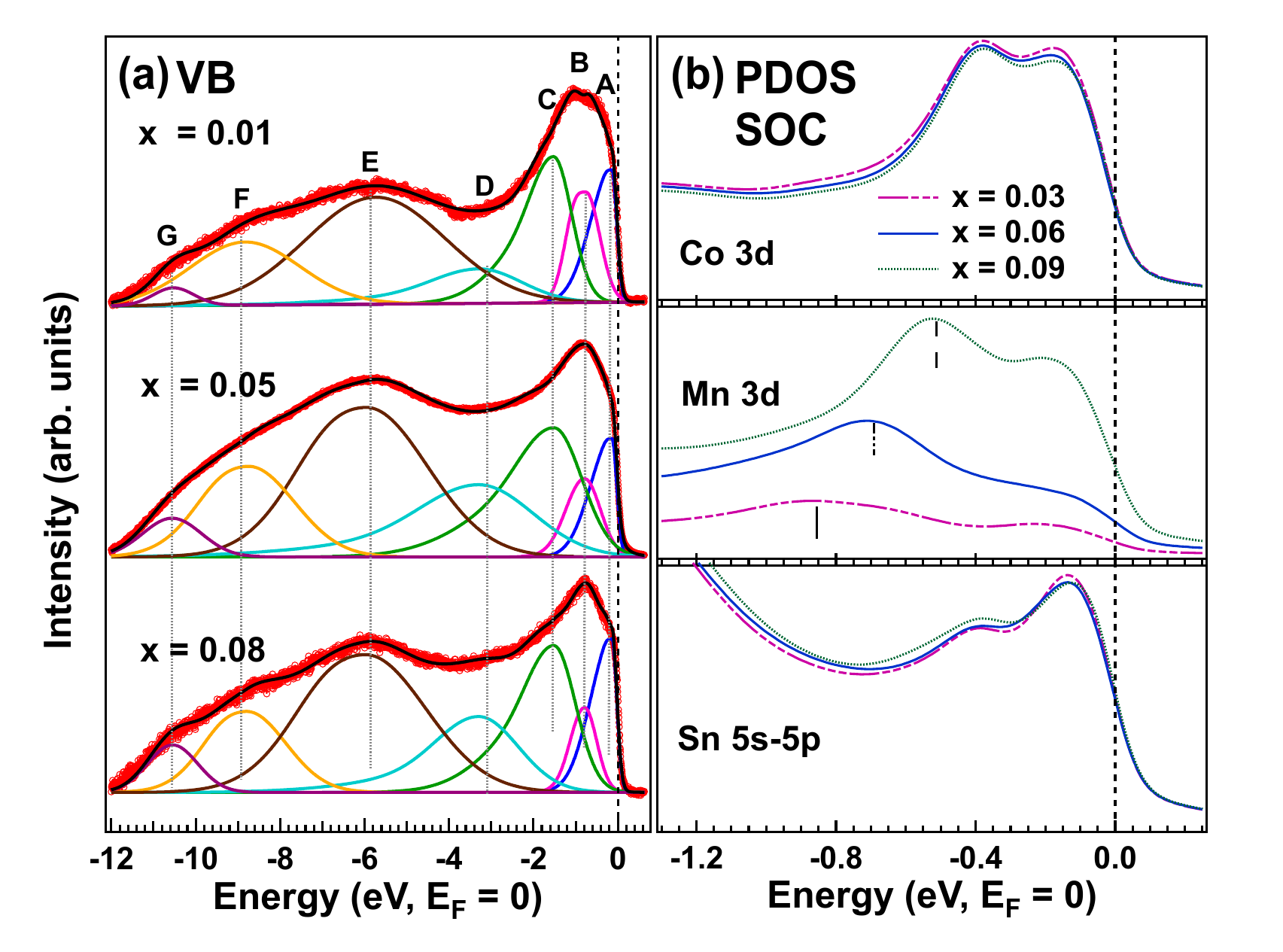}
	\vskip -0.2cm
	\caption {(a) VB spectra of Co$_{1-x}$Mn$_x$Sn fitted with Gaussian peaks. The dashed lines in (a) are drawn to show the energy position of the bulk band states for all the compositions (details described in the text). (b) The broadened PDOS of Co $3d$, Mn $3d$ and Sn $5s-5p$. The ticks shows the position of Mn $3d$ peak for $x$~=~0.03, 0.06 and 0.09.}
	\label{fig4}
	\vskip -0.2cm
\end{figure}

 Fitting of the VB spectra of $x$ = 0.01, 0.05, and 0.08 was carried out using Gaussian peaks (in Fig. 5(a)) to estimate the energy position of the VB features. In Fig. 5(a), the feature A (blue-colored peak) corresponds to the flat band state, while the feature B (pink-colored peak) is the position of the Dirac point. In all the Co$_{1-x}$Mn$_x$Sn samples, we find that the energy position of the flat band shifts to -0.14~eV below $E_F$ compared to the parent CoSn, where the flat band was located at -0.2~eV below $E_F$ \cite{Vijay24,Vijay23}. The energy position of the Dirac point (B) for parent CoSn was reported at -0.6~eV \cite{Vijay24}, while in the Mn-doped CoSn compositions (Fig. 5(a)), we find that the feature B lies around -0.8~eV. On comparing the intensity and FWHM of the valence band features of $x$ = 0.01, 0.05, and 0.08 in Fig. 5(a), we have found some interesting observations. First, the FWHM of the features A, B, and C corresponding to the hybridized Co $3d$ and Mn $3d$ states near $E_F$ are found to be narrower in $x$ = 0.01 than in both $x$ = 0.05 and $x$ = 0.08. Similar narrow core level peaks have been observed for $x$ = 0.01 compared to $x$ = 0.05 and 0.08 in Fig. 3 (a)-(d). The increase in the FWHM with the increase in $x$ is associated with the increase in the hybridization. Second, comparing the intensity ratio of feature A and B, we find that the ratio $I_A$/$I_B$ for $x$ = 0.01, 0.05, and 0.08 is 1.2, 1.5, and 1.8, respectively, which indicates that the localization effect of the flat band increases with an increase in $x$. Third, the energy position of the features B, C, D, E, F, and G remains the same, but there is an increase in the intensity of these states for $x$ = 0.05 and 0.08 as compared to $x$ = 0.01. 
 
  In Fig. 5(b) we have shown the broadened partial density of Co $3d$, Mn $3d$, and Sn $5s-5p$ states to have a direct comparison with the experimental VB. Broadening has been carried out by multiplying the PDOS with the Fermi function at 300~K and convoluted with a Voigt function. The FWHM of the Gaussian component is taken to be 0.1 eV of the Voigt function, which represents the maximum instrumental resolution at 300~K. The energy dependent Lorentzian FWHM that represents the life-time broadening is 0.2E, where E is the energy with respect to $E_F$. The inelastic background and the matrix elements are not considered in the broadening. As the Mn doping concentration is low so we find that there are minimal changes in the PDOS of Co $3d$ and Sn $5s-5p$ states of $x$~=~0.03, 0.06, and 0.09, as shown in Fig. 5(b). In the Co $3d$ states, we can see that there is a decrease in PDOS at $\approx$-0.14~eV  and an increase in the PDOS at $\approx$-0.3~eV for $x$~=~0.09 as compared to $x$~=~0.03 and 0.06. Similar behavior has been observed for the Sn $5s-5p$ states in Fig. 5(b) for $x$~=~0.09 as compared to $x$~=~0.03 and 0.06. The Mn $3d$ PDOS in Fig. 5(b) not only showed enhancement in the intensity of the valence band features with the increase in $x$ (see ticks in Fig. 5(b)) but also a shifting of the bands towards $E_F$. Thus, the changes in spectral density of the state near $E_F$ (feature A) are associated with the hybridization of Co $3d$ and Mn $3d$ states, while the enhancement in intensity of VB features D, E, F, and G with the increase in $x$ is associated with the Sn $5s-5p$ states, which are hybridized with the Co $3d$ and Mn $3d$ states. Thus, the transport properties in these systems largely depend on the hybridized Co $3d$ and Mn $3d$ states near to the $E_F$.

\begin{figure} [h]
	\epsfxsize=120mm
	\epsffile{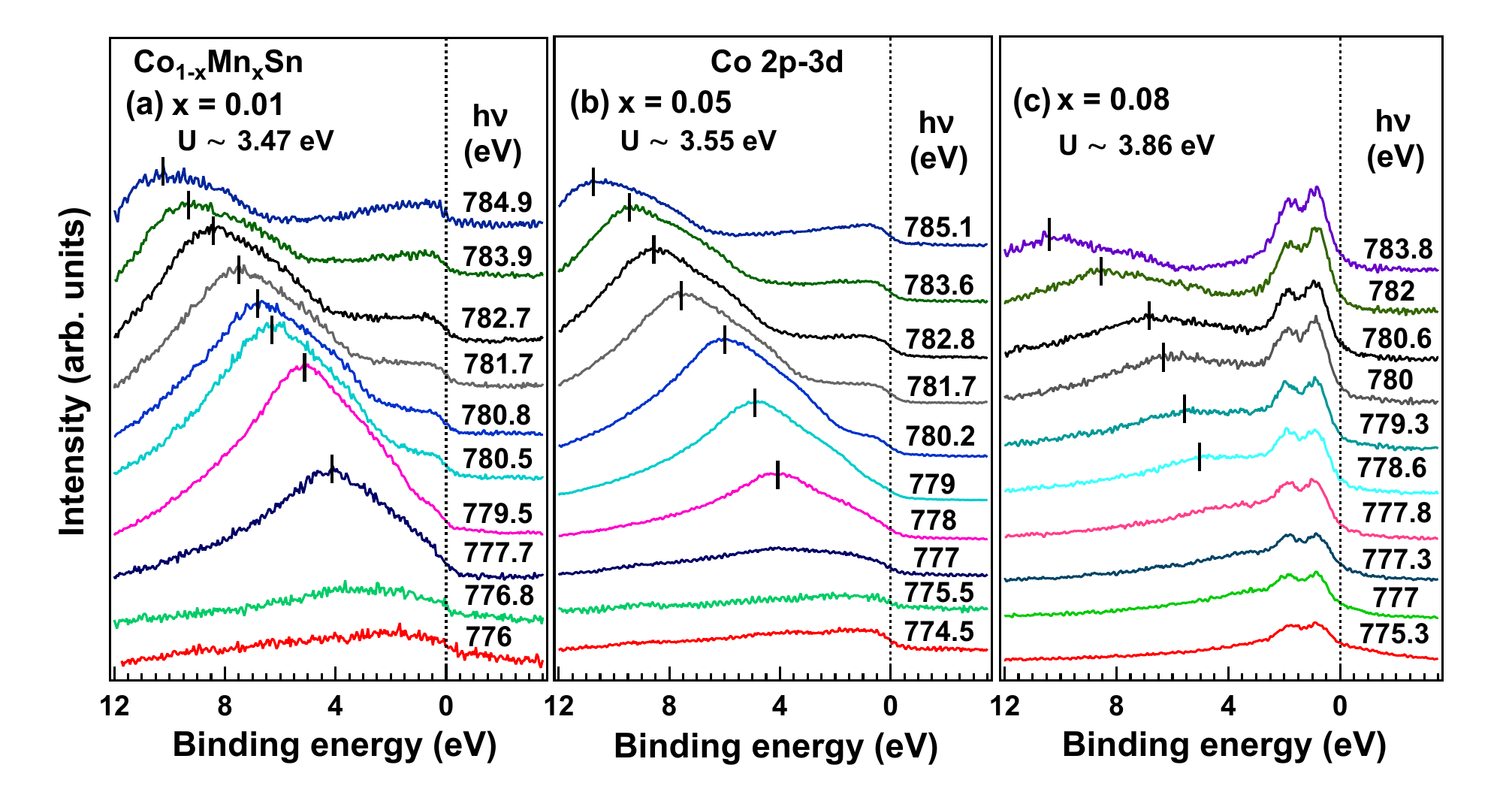}
	\vskip -0.2cm
	\caption {RPES measurement across Co $2p_{3/2}- 3d$ resonance for Co$_{1-x}$Mn$_x$Sn with $x$ = 0.01, 0.05, 0.08 shown in (a), (b), and (c) respectively. Ticks show the position of the LVV Auger feature. The experimentally estimated values of $U$ for $x$ = 0.01, 0.05, and 0.08 are shown in (a), (b), and (c).}
	\label{fig5}
	\vskip -0.2cm
\end{figure}

The electron localization effect observed in the VB is associated with the on-site Coulomb correlation energy ($U$). $U$ is defined as the energy required to transfer an electron within the same band between two atoms in a solid that are initially in the same valence state. Thus, from the photoemission experiments, which largely present the single-particle picture, the value of $U$ can be determined from the difference in the energy position of the $3d^{n-1}$ and $3d^{n-2}$ states. Here, $3d^{n-1}$ is the energy position after the absorption of photons in the direct photoemission process, while the $3d^{n-2}$ state can be obtained if there is an auger feature seen in the valence band. To experimentally estimate the value of Coulomb correlation energy, we have performed the RPES measurements across the Co $2p_{3/2}$-$3d$ transition by varying the incident photon energies from 773–785 eV, as shown in Figs. 6(a), (b), and (c). An enhanced intensity of the Co $3d$ states is observed when the photon energy exceeds the resonance value indicated by the ticks in Fig. 6. This enhancement is attributed to the LVV Auger feature, which shifts toward higher binding energies with the increasing photon energy. The LVV Auger process is a final-state effect in which the resulting state contains two holes in the valence band. In this process, the incident photon excites an electron from the $2p$ core level, creating a core hole. This core hole is then filled by the valence electrons, releasing energy that ejects another valence electron, producing a two-hole final state. These two holes experience Coulomb repulsion, given by $U$~=~[$E_{2p}$-($h\nu$ - $E_{LVV}$)]- $2\epsilon_{3d}$, where $U$ represents the difference between the LVV Auger energy [$E_{2p}$-($h\nu$ - $E_{LVV}$)], and the average energy of two uncorrelated valence holes $2\epsilon_{3d}$. $E_{2p}$ is the binding energy of the Co $2p$ state obtained from XPS measurements (Fig. 3(a)), $E_{LVV}$ is the binding energy of the LVV Auger feature, and $\epsilon_{3d}$ is the binding energy of the highest occupied Co $3d$ state near $E_F$ $\approx$ 0.14~eV (feature A) in Figs. 4 (b), (c), and (d). This method of determining $U$ experimentally is a well established “Cini–Sawatzky method” \cite{Cini77, Sawatzky77}, which has been used to determine on-site Coulomb correlation energy in several systems \cite{Perfetto07, Treglia81, Bhobe10, Kuhn25}. The value of $U$ for the Co $3d$ state is found to increase from 3.47~eV for $x$~=~0.01 to 3.55~eV for $x$~=~0.05 and 3.86~eV for $x$~=~0.08, as mentioned in Fig. 6. This is a very important observation which indicates that on-site interaction strength of Co $3d$ states depends largely on the low-energy hybridization with the Mn $3d$ states.

\begin{figure}
	\epsfxsize=100mm
	\epsffile{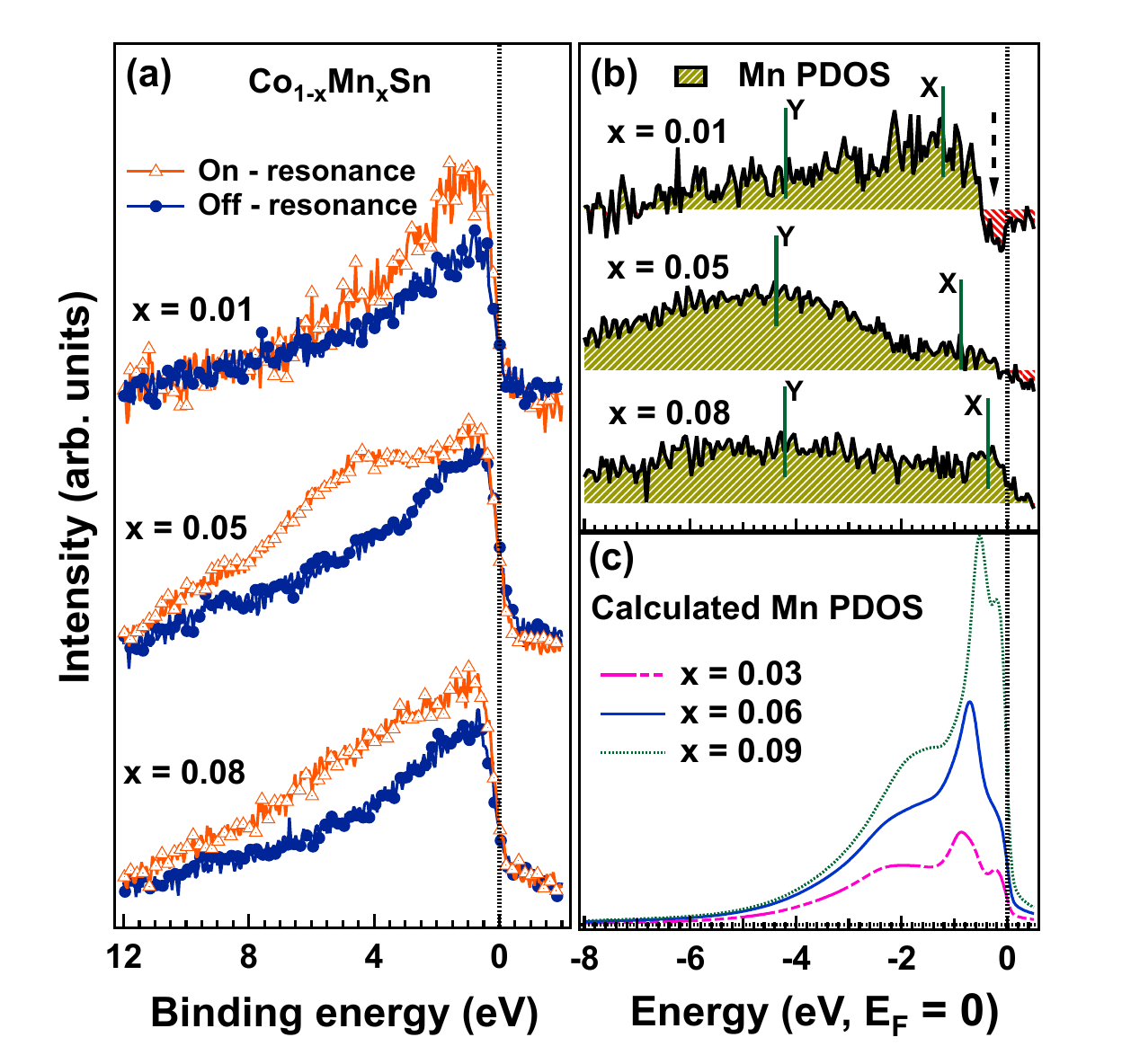}
	\vskip -0.2cm
	\caption {RPES measurement across Mn $2p_{3/2}-3d$ resonance showing (a) the off-resonance spectrum (solid circle) and the on-resonance spectrum (open triangle). The shaded spectrum in (b) shows the partial density of Mn $3d$ bulk states calculated by subtracting the off-resonance spectrum from the on-resonance spectrum. The calculated Mn $3d$ PDOSs for $x$~=~0.03, 0.06 and 0.09 are shown in (c).}
	\label{fig6}
	\vskip -0.2cm
\end{figure}

In the case of the Mn $2p_{3/2}$-$3d$ resonance, we have not observed the signature of the LVV Auger feature.  Thus, the value of $U$ for the Mn $3d$ states could not be estimated experimentally. The VB spectra recorded across the Mn $2p_{3/2}$-$3d$ resonance (634-645~eV) are plotted as contour plots and shown in the supplementary information, Fig. S2. In Fig. 7(a), we have shown the on-resonance spectrum (open triangle) and off-resonance spectrum (solid circle), measured at and below the resonance energy as marked in the supplementary information, Fig. S2. The difference spectrum (with shaded regions) shown in Fig. 7 (b) is obtained by subtracting the off-resonance spectrum from the on-resonance spectrum. The difference spectrum gives the information about the Mn $3d$ PDOS. In Fig. 7(b), an antiresonance dip (marked by an arrow, a shaded red region) is observed near $E_F$, which indicates that dominating Mn $3d$ states lie near $E_F$. The antiresonance dip is found to be more prominent in $x$~=~0.01 and decreases in $x$~=~0.05 and is absent in $x$~=~0.08. Moreover, the green shaded region in Fig. 7(b) indicates the PDOS of Mn $3d$ states that are hybridized with the Co $3d$ and Sn $5s-5p$ states with two prominent features denoted as X and Y. There is systematic intensity variation observed in the features X and Y. For $x$~=~0.01, 0.05, and 0.08, the ratio of $I_X$/$I_Y$ is 2.1, 0.4, and 0.7, respectively. A larger ratio of $I_X$/$I_Y$ indicates a larger contribution of bulk states near the $E_F$. The smaller value of $I_X$/$I_Y$ and the drastic change in the PDOS of the hybridized Mn $3d$ states in $x$~=~0.05 near $E_F$ indicate enhanced contribution from the surface states responsible for the anomalous behavior in $S$. In CoSn it is well reported that the topological states associated with the Dirac point lies at 0.6 eV and flat band lies between 0.2 to 0.3 eV \cite{Vijay24, Meier20, Sales21, Xie21}. Thus, the DOS lying near to the $E_F$ contributes to the topological properties on the surface in these systems, while the states lying away from $E_F$ are mostly the bulk states. With the increase in $x$ in Fig. 7(b), we have observed that there is a shift of the feature X towards $E_F$ while feature Y shifts towards higher binding energy with increasing $x$. In Fig. 7(c), the calculated Mn $3d$ PDOS for $x$~=~0.03, 0.06, and 0.09 are shown. In line with the experimental observation in Fig. 7(b), we find that there is not only enhancement in the localized density of states near $E_F$ with the increase in $x$, but also the centroid of Mn $3d$ PDOS gets shifted towards the $E_F$. These results clearly showed that the localized Mn $3d$ states are pinned to $E_F$ and this is the reason that the determination of $U$ for Mn $3d$ states could not be obtained from the VB studies.

\begin{figure}[h]
	\epsfxsize=120mm
	\epsffile{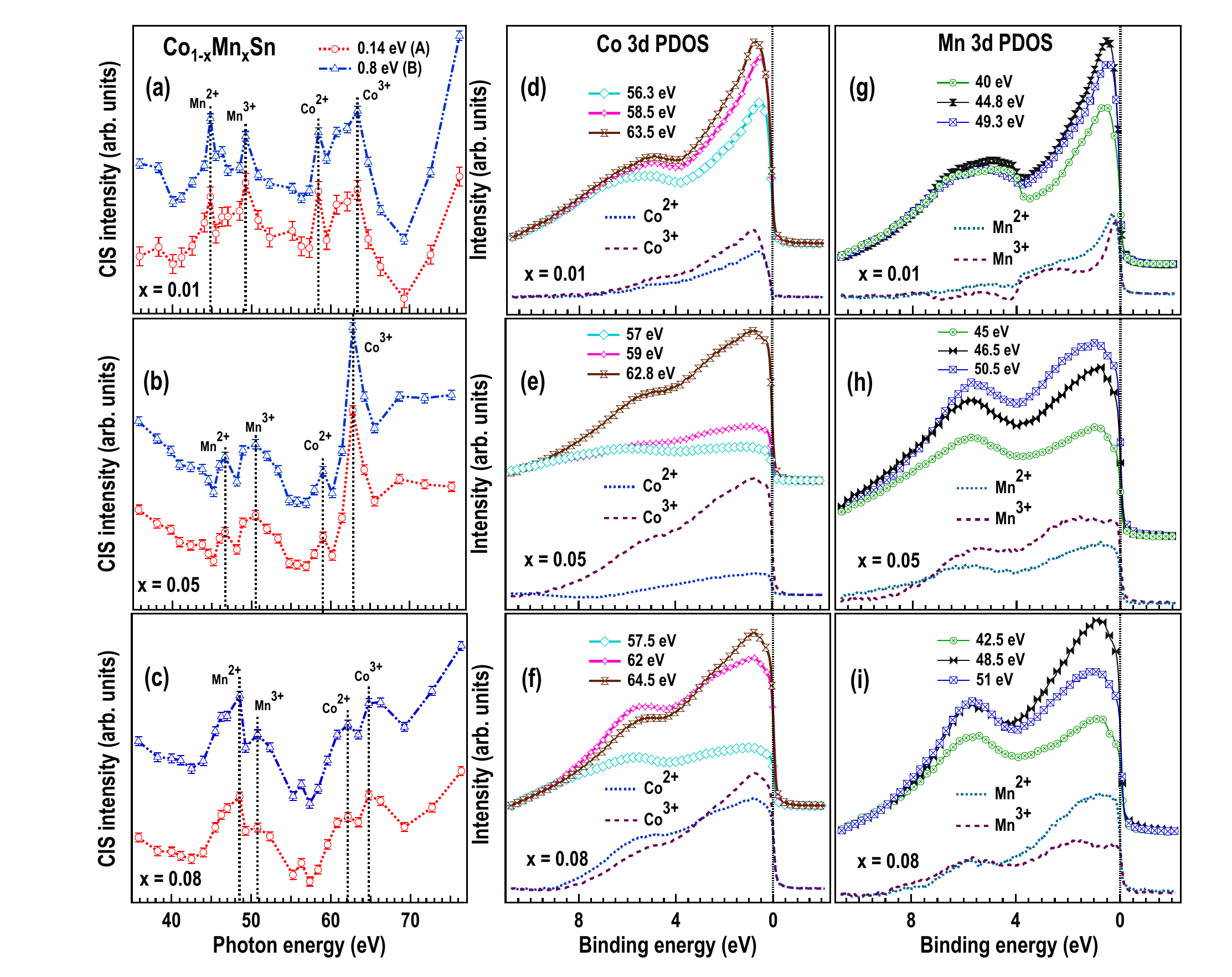}
	\vskip -0.2cm
	\caption {RPES measurement across Mn $3p-3d$ and Co $3p-3d$ transitions showing the constant initial state (CIS) plots in (a) to (c) for x = 0.01, 0.05, and 0.08, respectively. The divalent and trivalent states corresponding to Mn $3d$ and Co $3d$ states are marked by dashed lines in the CIS plots. (d) to (f) shows the off-resonance spectrum and the on-resonance spectrum (for Co$^{2+}$ and Co$^{3+}$ states). The partial densities of Co$^{2+}$ and Co$^{3+}$ states are calculated by subtracting the off-resonance spectrum from the on-resonance spectrum (discussed in detail in the text). (g) to (i) show the off-resonance spectrum and the on-resonance spectrum (for Mn$^{2+}$ and Mn$^{3+}$ states). The partial densities of Mn$^{2+}$ and Mn$^{3+}$ states are calculated by subtracting the off-resonance spectrum from the on-resonance spectrum (discussed in detail in the text).}
	\label{fig7}
	\vskip -0.2cm
\end{figure}

RPES measurement across the Mn $3p-3d$ and Co $3p-3d$ resonance energies for all $x$ are shown in the contour plots in the supplementary information (Fig. S3). The constant initial state plots showing the photon energy dependence of the flat band (feature A) and the Dirac point (feature B) for $x$~=~0.01, 0.05, and 0.08 are shown in Figs. 8(a)–(c). We find that there are two prominent resonance features across both the Co $3p-3d$ and Mn $3p-3d$ resonances due to the contribution from both divalent (2+) and trivalent (3+) states present in this system. These states are also prominent in the contour plots in Fig. S3 of the supplementary information. Divalent contributions like Co$^{2+}$ and Mn$^{2+}$ are the stable electronic states, while trivalent contributions like Co$^{3+}$ and Mn$^{3+}$ arise due to the dynamic valence fluctuation associated with the hopping of the electrons in the Kagome lattice. A similar kind of valence fluctuation has also been seen in Co$_{1-x}$Fe$_x$Sn \cite{Vijay24} and in Fe$_{1-y}$Co$_y$Sn\cite{Vijay25} systems. The resonance energies (dashed lines in Figs. 8 (a)-(c)) corresponding to both Mn $3d$ and Co $3d$ states are found to shift towards higher photon energies with the increase in $x$ from 0.01 to 0.08. The resonance energy gives the information of the binding energy of the discrete autoionizing state. When the value of the resonance energy of a particular $3d$ state is greater than the $3p$ threshold energy which means it has enough total energy to knock out an electron, implies that the $3d$ state has finite mixing with the continuum and participates in conduction. When the value of the resonance energy of a particular $3d$ state is less than the $3p$ threshold energy it means the valence $3d$ electrons do not have enough energy to come out, indicating that the $3d$ electrons are trapped and have localized character. Thus, the value of the resonance energy of Co$^{2+}$ and Mn$^{2+}$ states signifies that these are the localized states in the valence band lying below $E_F$ while the value of the resonance energy of Co$^{3+}$ and Mn$^{3+}$ states signifies that these states participate in conduction. 

In Figs. 8 (d)-(f), we have shown the Co $3p-3d$ off-resonance VB spectra compared with the on-resonance VB spectra at Co$^{2+}$ and Co$^{3+}$ resonances for all $x$. Similarly, in Figs. 8 (g)-(i), we have shown the Mn $3p-3d$ off-resonance VB spectra compared with the on-resonance VB spectra at Mn$^{2+}$ and Mn$^{3+}$ resonances for all $x$. The PDOS of Co$^{2+}$ and Mn$^{2+}$ states (dotted spectrum in Figs. 8 (d)-(i)) and Co$^{3+}$ and Mn$^{3+}$ states (dashed spectrum in Figs. 8 (d)-(i)) can be extracted by subtracting the off-resonance VB spectrum from the on-resonance VB spectrum. For $x$~=~0.01, the PDOS of Co$^{2+}$ and Co$^{3+}$ states, as shown in Fig. 8 (d), can be obtained by subtracting the 56.3~eV (off-resonance) spectrum from the 58.5~eV (on-resonance Co$^{2+}$) spectrum and the 63.5~eV (on-resonance Co$^{3+}$) spectrum separately, while the PDOS of Mn$^{2+}$ and Mn$^{3+}$ states, as shown in Fig. 8 (g), can be obtained by subtracting the 40~eV (off-resonance) spectrum from the 44.8~eV (on-resonance Mn$^{2+}$) spectrum and the 49.3~eV (on-resonance Mn$^{3+}$) spectrum separately. For $x$~=~0.05, the PDOS of Co$^{2+}$ and Co$^{3+}$ states, as shown in Fig. 8(e), can be obtained by subtracting the 57~eV (off-resonance) spectrum from the 59~eV (on-resonance Co$^{2+}$) spectrum and the 62.8~eV (on-resonance Co$^{3+}$) spectrum separately, while the PDOS of Mn$^{2+}$ and Mn$^{3+}$ states, as shown in Fig. 8(h), can be obtained by subtracting the 45~eV (off-resonance) spectrum from the 46.5~eV (on-resonance Mn$^{2+}$) spectrum and the 50.5~eV (on-resonance Mn$^{3+}$) spectrum separately. For $x$~=~0.08, the PDOS of Co$^{2+}$ and Co$^{3+}$ states, as shown in Fig. 8(f), can be obtained by subtracting the 57.5~eV (off-resonance) spectrum from the 62~eV (on-resonance Co$^{2+}$) spectrum and 64.5~eV (on-resonance Co$^{3+}$) spectrum separately, while the PDOS of Mn$^{2+}$ and Mn$^{3+}$ states, as shown in Fig. 8(i), can be obtained by subtracting the 42.5~eV (off-resonance) spectrum from the 48.5~eV (on-resonance Mn$^{2+}$) spectrum and 51~eV (on-resonance Mn$^{3+}$) spectrum separately. 
 
Comparing the PDOSs of Mn$^{2+}$ and Mn$^{3+}$ states for all $x$ in Fig. 8 (g)-(i), we find that $x$~=~0.01 shows the density of Mn$^{2+}$ and Mn$^{3+}$ states near $E_F$ has equal contribution, while for $x$~=~0.05, the density of Mn$^{3+}$ states dominates over the Mn$^{2+}$ states, and for $x$~=~0.08, the Mn$^{2+}$ states are found to dominate over the Mn$^{3+}$ states. Thus, there are different kinds of contributions of Mn$^{2+}$ and Mn$^{3+}$ states observed with the increase in $x$. Mn$^{2+}$ PDOS near the $E_F$ contributes to the localized character of the flat band state, while Mn$^{3+}$ PDOS contributes to the states that participate in the conduction. Thus, there is enhanced density of conduction electrons (Mn$^{3+}$ states) in $x$~=~0.05, which gives rise to a large value of thermoelectric power factor (7 mW$m^{-1}K^{-2}$) as obtained in Fig. 2(d). For $x$~=~0.01, we find that the localized states (Mn$^{2+}$ states) and the conduction electrons (Mn$^{3+}$ states) have nearly the same contribution at $E_F$, which indicates that there will be an interplay between the density of states as a function of temperature, which gives rise to a decrease in thermoelectric power factor with the rise in temperature (see Fig. 2(d)). For $x$~=~0.08, the localized states (Mn$^{2+}$ states) have a larger contribution than the conduction electrons (Mn$^{3+}$ states), which gives rise to an almost constant thermoelectric power factor as a function of temperature (see Fig. 2(d)). The Co$^{2+}$ and Co$^{3+}$ states in Fig. 8 (d)-(f) showed a similar trend for all the compositions, with the contribution of Co$^{3+}$ states larger than the Co$^{2+}$ states. We find that the contribution of the conduction electrons associated with the Co$^{3+}$ state is much larger in $x$~=~0.05 than in the $x$~=~0.01 and 0.08, which is associated with the hybridization of the Co $3d$ states with the Mn $3d$ and Sn $5s-5p$ states in these compositions. Thus, we conclude that the behavior of the thermoelectric power factor in the Co$_{1-x}$Mn$_x$Sn system solely depends on the PDOS of Mn $3d$ states near $E_F$ and its hybridization with the other valence electrons.        

 \begin{figure}[h]
	\epsfxsize=120mm
	\epsffile{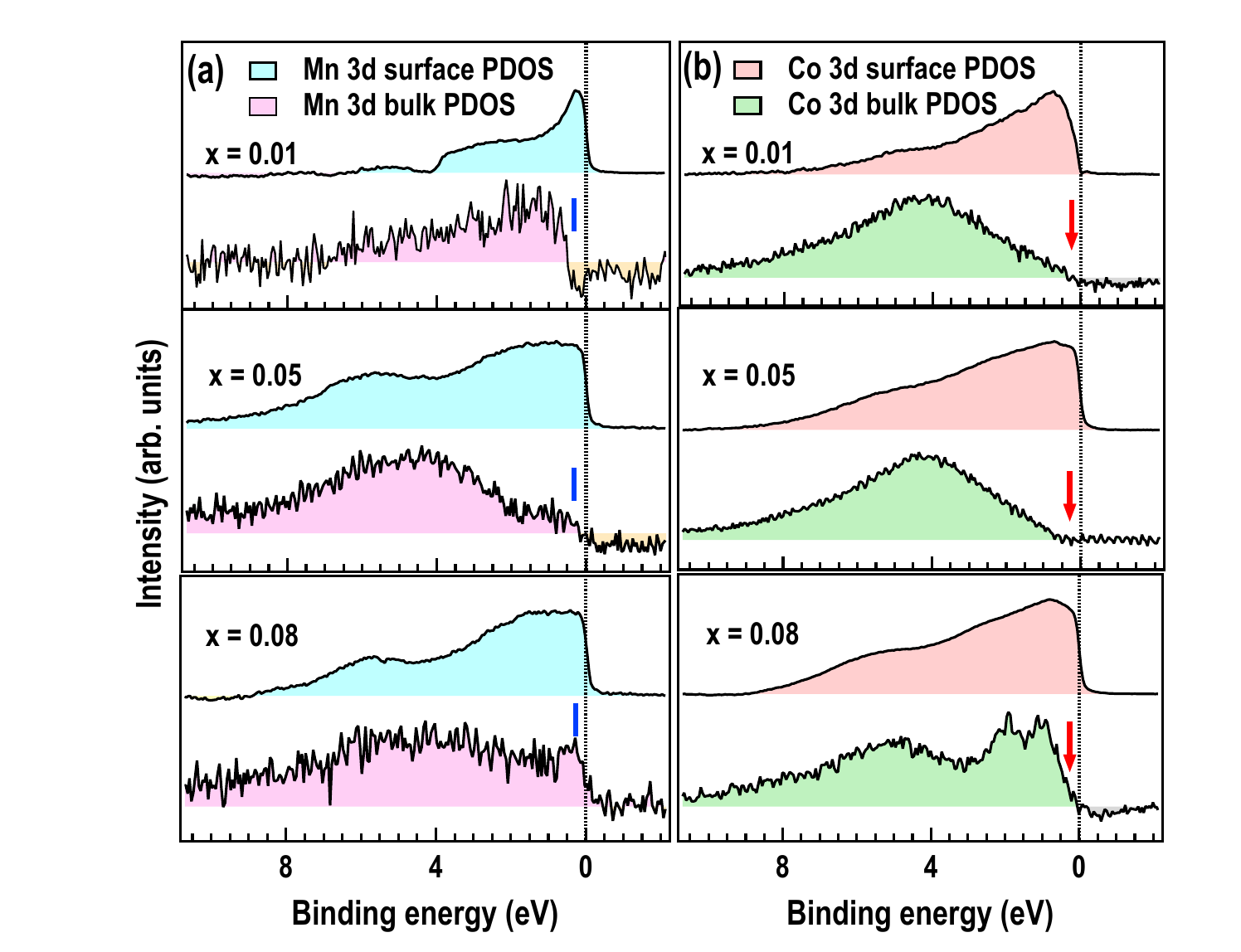}
	\vskip -0.2cm
	\caption {Comparison of the bulk and surface PDOS of (a) Mn 3$d$ and (b) Co 3$d$ determined experimentally from RPES measurements for Co$_{1-x}$Mn$_{x}$Sn ($x$ = 0.01, 0.05, and 0.08). }
	\label{fig7}
	\vskip -0.2cm
\end{figure}

To understand the effect of $U$ we have shown the bulk and surface PDOS of Mn 3$d$ and Co 3$d$ states in Fig. 9 (a) and (b), respectively determined from the RPES data \cite{Vijay24, Vijay25}.  The surface DOS for both Co 3$d$ and Mn 3$d$ states are dominating at $E_F$ while the bulk DOS of both Co 3$d$ and Mn 3$d$ states showed gap near $E_F$.  As $U_{Co}$ increases from 3.47~eV to 3.86~eV between $x$ = 0.01 to 0.08 we find that the gap near $E_F$ for bulk Mn 3$d$ states (marked by blue ticks in Fig. 9(a)) gets filled with the increase in $x$. For the bulk Co 3$d$ states (marked by red arrows in Fig. 9(b)) showed  that the gap near $E_F$ increases between $x$ = 0.01 and 0.05 which is associated with the increased $U_{Co}$ but for $x$ = 0.08 new features in PDOS of Co 3$d$ states appears due to the increased hybridization between Co and Mn 3$d$ states. Thus, our experimental results indicate that the on-site interaction strength of Co 3$d$ states depends largely on the low-energy hybridization with the Mn 3$d$ states. It is thus clear from Fig. 9 that both surface and bulk DOS contributes for the charge carrier concentration and the value of $S$. As it is well known that the value of $S$ is generally very large for the insulators while it is small for the metals. In Fig. 9 we find that the bulk DOS which showed gap near $E_F$ due to the presence of $U$ contributes to the value of $S$ while the charge carrier concentration and mobility of the charge carriers depends on the surface DOS. So, the bulk-surface interaction in these topological systems plays a major role in the thermoelectric properties.  

 \begin{figure}[h]
	\epsfxsize=120mm
	\epsffile{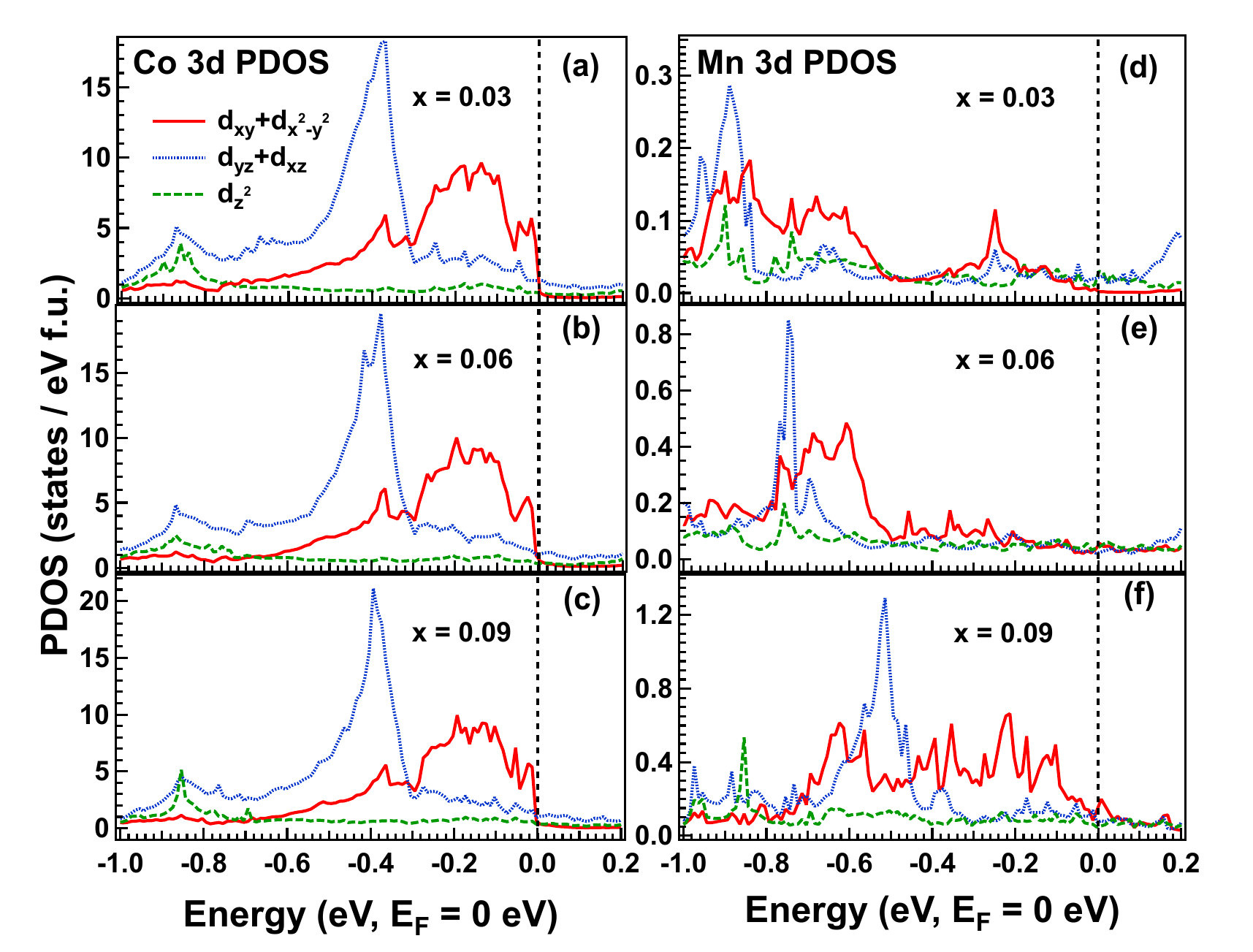}
	\vskip -0.2cm
	\caption {Contribution of in-plane $d_{xy}$ + $d_{x^2-y^2}$ orbitals and out-of-plane $d_{yz}$ + $d_{xz}$ and $d_{z^2}$ orbitals in Co$_{1-x}$Mn$_x$Sn ($x$~=~0.03, 0.06 and 0.09) for (a)-(c) Co $3d$ PDOS and (d)-(f) Mn $3d$ PDOS.}
	\label{fig7}
	\vskip -0.2cm
\end{figure}

Bulk-surface interactions can be explained in terms of the orbital hybridization. Hence, we have carried out the analysis of orbital projected DOS from the DFT calculations for all $x$ and are shown in Figs. 10(a)-(c) for Co $3d$ states and Figs. 10(d)-(f) for the Mn $3d$ states. The $d_{xy}$ + $d_{x^2-y^2}$ orbitals are the in-plane orbitals, and the $d_{yz}$ + $d_{xz}$ and $d_{z^2}$ orbitals are the out-of-plane orbitals in the Kagome lattice \cite{Vijay24}. For Co $3d$ states in Figs. 10(a)-(c), the $d_{xy}$ + $d_{x^2-y^2}$ orbitals contribute to the states at the $E_F$ with a maximum around -0.13~eV, which is the energy position of the flat band while the $d_{yz}$ + $d_{xz}$ orbitals have very small DOS at $E_F$ and a maximum at around -0.4~eV, which is near to the Dirac point position. The interesting observation in Co 3$d$ orbitals is that there is no DOS above $E_F$ for the in-plane $d_{xy}$ + $d_{x^2-y^2}$ orbitals, which indicates that the electrons are trapped in these orbitals and do not participate in conduction that gives rise to the Co$^{2+}$ ground state. Above $E_F$, the contribution of out-of-plane $d_{yz}$ + $d_{xz}$ orbitals is found to be more than any other orbitals, which indicates that there is finite probability of hopping of the electrons to the conduction band, which gives rise to the Co$^{3+}$ ground state. Moreover, with the increase in $x$, we find that both the in-plane and out-of-plane orbitals show a decrease in the FWHM, which indicates an increase in the localization effects. The PDOS of in-plane and out-of-plane orbitals of the Co $3d$ states (Figs. 10(a)-(c)) show a good agreement with the RPES data, where we find that the density of Co$^{3+}$ states is higher than the Co$^{2+}$ states in the valence band for all x. For Mn $3d$ PDOS in Figs. 10(d)-(f), the out-of-plane $d_{yz}$ + $d_{xz}$ orbitals, which contribute to Mn$^{3+}$ states, are found to shift from -0.88~eV to -0.5~eV towards $E_F$ when $x$ varies from 0.03 to 0.09. The in-plane orbitals $d_{xy}$ + $d_{x^2-y^2}$, which contribute to Mn$^{2+}$ states, is found to remain at the same energy position around -0.6 eV; however, the FWHM of the feature around -0.6 eV (red spectra in Figs. 10(d)-(f)) is found to decrease with increasing $x$. The decrease of FWHM is associated with the enhancement in the localization effects, which corroborates with the RPES results. Thus, the in-plane and out-of-plane orbitals of Mn $3d$ have different trends, where we find that the in-plane $d_{xy}$ + $d_{x^2-y^2}$ orbitals of both Co and Mn are hybridized and showed the signature of enhanced localization effects in the flat band states while the out-of-plane $d_{yz}$ + $d_{xz}$ orbitals of Mn are more hybridized with the Sn $5s-5p$ states, which leads to the changes in the spectral shape of the valence band. Different energy positions of in-plane and out-of-plane $3d$ orbitals of Co and Mn atoms indicate the finite probability of hopping of the electrons that explains the origin of valence fluctuations in this system.  

\begin{figure}[h]
	\epsfxsize=120mm
	\epsffile{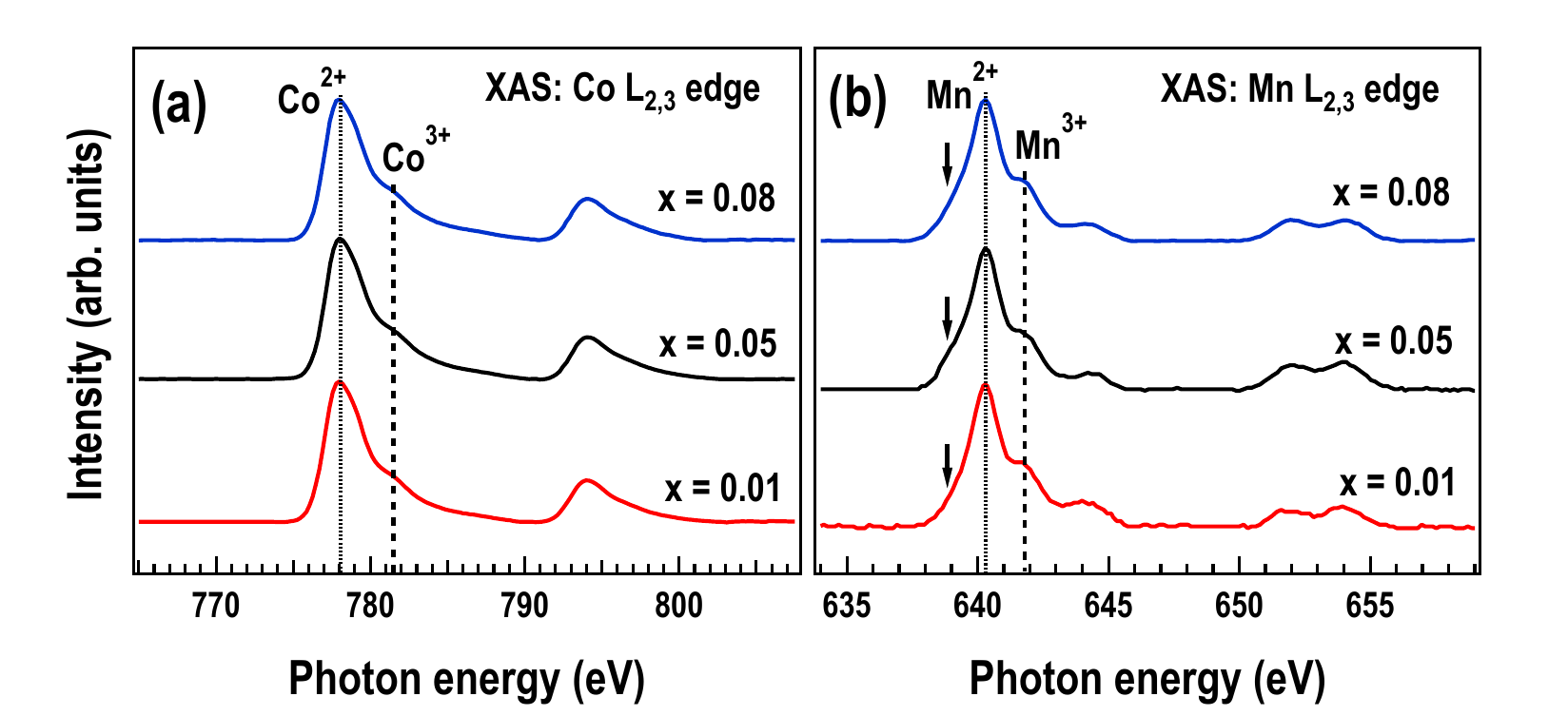}
	\vskip -0.2cm
	\caption {XAS spectra for Co$_{1-x}$Mn$_x$Sn at (a) Co L$_{2,3}$ edge and (b) Mn L$_{2,3}$ edge. Solid and dashed lines denotes the energy position of the divalent (2+) and trivalent (3+) states of both Co and Mn atoms. The arrow in (b) shows the signature of the Mn$^{3+}$ state.}
	\label{fig7}
	\vskip -0.2cm
\end{figure}

Further, the XAS measurements on Co$_{1-x}$Mn$_x$Sn at the Co L$_{2,3}$ edge and Mn L$_{2,3}$ edge were performed to confirm the presence of divalent and trivalent states as shown in Fig. 11 (a) and (b). A linear background has been subtracted from the raw XAS spectra of all $x$. Two prominent contributions due to divalent and trivalent states are observed at both the L$_3$ and L$_2$ edges of Co and Mn in Figs.11 (a) and (b), respectively. The presence of similar kinds of valence fluctuating states was reported in Co$_{1-x}$Fe$_x$Sn \cite{Vijay24}. It was attributed that the valence fluctuation in these Kagome materials arises due to the different nature of the atomic orbitals in-plane and out-of-plane in the Kagome lattice. Thus, the XAS results corroborate with the RPES results and the DOS calculations. 

As the performance of thermoelectric materials is governed by the nature of electronic bands at and near $E_F$ \cite{Tottoczko24, Wang17}. We find that there are two different kinds of topological localized flat band states (divalent) and less localized Dirac band states (trivalent) contribute in transport properties. DOS calculations and RPES studies showed that the divalent Mn $3d$ states shift towards $E_F$ with the increase in $x$. Moreover, for both $x$~=~0.01 and 0.08 the PDOS of Mn$^{2+}$ state is found to be more than the Mn$^{3+}$. The reason for getting a large thermoelectric power factor for $x$~=~0.05 is because it has very large PDOS of both Mn$^{3+}$ and Co$^{3+}$ states at $E_F$ which contributes to the enhanced conductivity.    

\section{Conclusions}

Doping Mn at the Co site in the Co$_{1-x}$Mn$_x$Sn Kagome lattice was found to induce both structural and electronic disturbances in this material. Structural disturbance occurs due to the larger atomic radius of Mn than Co, which causes an increase in the lattice parameters with increasing $x$. Electronic disturbance occurs because the unpaired Mn $3d$ electrons hybridize with the Co $3d$ and Sn $5s-5p$ states, that gives rise to the broadening of the core-level and valence band peaks. A flat band was found to lie at -0.14~eV for all $x$. Theoretical DOS calculation showed that the hybridized Co and Mn $3d$ states not only showed systematic variation in the density of states near $E_F$, but also there is a shift of the Mn $3d$ states towards $E_F$ with the increasing $x$. The analysis of orbital projected DOS obtained from the DFT calculations showed that the in-plane orbitals of Mn $3d$ are more hybridized with the Co $3d$ orbitals, while the out-of-plane orbitals of Mn $3d$ are hybridized with the Sn $5s-5p$ states. The Coulomb correlation of the Co $3d$ states was found to increase with the increasing $x$. Anomalous behavior observed in $S$ for $x$~=~0.05 with a very large thermoelectric power factor of 7 mW$m^{-1}K^{-2}$ is associated with the changes in the DOS at and near $E_F$. We find that the behavior of $S$ and the thermoelectric power factor in this system depends on the PDOS of the Mn $3d$ states and the contribution of the divalent and the trivalent states at and near $E_F$. The composition $x$~=~0.01, which has a comparable contribution of divalent and trivalent states, showed a decreasing trend in the power factor with the rise in temperature. The composition $x$~=~0.05, which has more dominating trivalent states than divalent states, showed an increasing trend in the power factor with the rise in temperature. The composition $x$~=~0.08, which has more dominating divalent states than trivalent states, showed an almost constant power factor with the rise in temperature. Thus, the tunable power factor with a small change in composition in the Co$_{1-x}$Mn$_x$Sn system promises important applications of these materials in thermoelectricity.

\section{Acknowledgment}
The authors wish to thank Dr. Pragya Tiwari  Head, Electron Microscopy Spectroscopy and Lithography Section, RRCAT, for her constant encouragement and support. Ms. Kritika Vijay is thanked for her help in the preparation of single crystals. Mr. Rakesh Kumar is thanked for his help in the photoemission experiments. Dr. Himanshu Srivastava is thanked for the TEM measurements. Mr. Sudip Nath and Dr. S. D. Singh are thanked for the XAS data.\\
 
\noindent $^*$Corresponding author E-mail address: soma@rrcat.gov.in.\\
Tel.: +91-731-244-2174;\\ Fax: +91-731-244-2140.\\
 	%\vskip -0.2cm
%\newpage
\vskip -0.6cm 
\nocite{*}
%\bibliography{aipsamp} 

\end{document}